# An Adaptive EEG Learning Framework for Early Mild Cognitive Impairment Detection Using Knowledge Distillation

Aditya P Kamath[#1], Xiaohui Tao[1], Taotao Cai[2], Prabal Datta Barua[1], Abdulkadir Sengur[3]

[1]School of Mathematics, Physics and Computing, University of Southern Queensland, Springfield Central, QLD 4300, Australia

[2]School of Mathematics, Physics, and Computing, University of Southern Queensland, Toowoomba, Queensland, Australia

[3]Electrical-Electronics Engineering Department, Technology Faculty, Firat University, Elazig, Turkey

## Abstract

Early and accurate detection of Mild Cognitive Impairment and Dementia remains an open issue in electroencephalogram (EEG)-based decision support systems. In this article, the researchers introduced an end-to-end adaptive EEG classification framework that combines multi-branch feature learning with knowledge distillation to improve the accuracy of classifying Normal, Mild Cognitive Impairment (MCI), and Dementia. They developed the framework to learn EEG features from multichannel resting-state EEG signals. The researchers used the EEG signal with three branches: graph-based Chebyshev graph convolutional features, temporal convolutional features, and graph wavelet features. They then fused the features using a teacher-student classification framework. The Teacher network guides the student network using cross-entropy, knowledge distillation, and feature-matching losses. The framework was tested on the CAUEEG-Dementia database using both multiclass and binary classification. Using 10-fold cross-validation, the Teacher and student networks achieved accuracies of 94.94% and 94.88%, respectively. In the binary classification task, the Student model achieved a mean accuracy of 95.89 ± 0.29%, sensitivity of 97.00 ± 0.47%, specificity of 93.81 ± 0.83%, precision of 96.71 ± 0.42%, and F1-score of 96.86 ± 0.22% over 10 runs. The ablation results further revealed that temporal modeling was the most critical component of the proposed framework, while the graph-based branches provided supporting contributions. The results demonstrate the proposed framework's ability to provide a stable, accurate, and interpretable solution for EEG-based classification of MCI, Normal, and Dementia conditions. It further demonstrates the potential benefits of combining adaptive feature learning and teacher-student optimization for cognitive impairment detection.

# 1. Introduction

MCI is the transition point between normal aging and more severe cognitive impairments. A person may experience severe problems with memory or thinking but can still carry out daily activities independently [1]. Alzheimer’s disease can be described as a progressive neurological disorder and the most common cause of dementia. At this point, cognitive impairments become more obvious, and eventually the patient begins to show signs of impaired ability to carry out daily activities [2]. It is important to note that EEG has become one of the main tools in this field because it is non-invasive and relatively easy to use. Another clear benefit is the high resolution, enabling real-time visualization of the functioning of neurons. The ability to do so is important for discovering changes in the synchronization of neurons that may appear before any symptoms are evident [3].

AI methods have found applications in EEG research more frequently in recent years, especially when it comes to MCI and AD detection. This interest stems from findings indicating a correlation between EEG electrophysiological patterns and MCI/AD. With further research, it is possible to create more efficient models, improving the use of EEG as a tool for decision support. The approach introduced by Kim et al. [1] is referred to as CEEDNet and is a type of end-to-end approach that makes use of a DCNN for classifying dementia and MCI using EEG signals. They propose a novel dataset named CAUEEG that consists of 1,379 EEG signals obtained from 1,155 subjects. The proposed technique is tested under two different classification tasks. Under three-class classification, which involves normal, MCI, and dementia classes, an accuracy of 74.66% is achieved. In the case of binary classification, which involves normal and abnormal classes, an accuracy of 79.16% is achieved. The corresponding ROC-AUC values for these two classification tasks were 0.90 and 0.86, respectively. In the systematic review conducted by Cassani et al. [2], the authors reviewed 112 journal articles on the application of AI techniques to analyze resting-state EEG for the diagnosis of AD and MCI. From the review, it is evident that the results reported in the literature were promising, with classification accuracies ranging from 70% to 90%. Sensitivity, specificity, and AUC values were also reported within the same range. McBride et al. [3] applied resting-state EEG features, such as spectral power, entropy, and complexity, followed by a support vector machine classifier. The dataset comprised 48 subjects: 15 normal, 16 early MCI, and 17 early AD. For the classification task among the normal, MCI, and AD groups, the authors reported a sensitivity of 85.4%. Grillenberger et al. [4] presented 1D and 2D deep learning models with self-attention mechanisms, referred to as 1D-Attention and 2D-Attention, to detect mild cognitive impairment (MCI) and preclinical cognitive decline from EEG signals. In their study, they used the publicly available CAUEEG dataset, which included 1,155 subjects (normal and patients with MCI), as well as the longitudinal CESA dataset, with 406 and 95 subjects. The proposed approach was evaluated on two different tasks. For MCI classification on the CAUEEG dataset, the 1D-Attention model achieved a test accuracy of 70.11%. For predicting preclinical cognitive decline on the CESA dataset, the 2D-Attention model achieved a test accuracy of 56.08% when combined with a transfer learning strategy. Li et al. [5] proposed a new deep learning framework, PowerSyncNet, to identify cognitive states, including Normal, MCI, and Dementia, from resting-state EEG signals. Their approach was based on functional connectivity features, specifically phase-locking value, extracted from different frequency bands such as theta, alpha, beta, and gamma. For training and testing, they used the publicly available CAUEEG dataset with 1,068 subjects, together with a privately collected dataset,

Emotion and Cognition EEG, comprising 33 subjects. The PowerSyncNet architecture exhibited better performance when compared to other competing deep learning models, achieving test accuracies of 85.55% for CAUEEG dataset and 90.83% for ECED dataset under the inter-subject classification setting. A study by Tveter et al. [6] presents a framework for examining how different types of ensemble learning techniques affect the performance of classification in terms of predictive accuracy and uncertainty in EEG classification between Normal, MCI, and Dementia categories. They use the Inception Network model and the CAUEEG dataset with 1,176 subjects. The proposed methods were tested under dataset shift conditions. Among the evaluated approaches, the Depth Ensemble model achieved 68.21% accuracy and a mean ROC-AUC of 0.83 on the test set, while the Deep Ensemble model reached 67.18% accuracy, a ROC-AUC of 0.84, and the lowest Brier score, providing the most reliable uncertainty estimates. Fiscon et al. [7] used Fourier and wavelet-based features, along with a decision tree classifier, to classify normal, MCI, and AD subjects using EEG signals. The authors used EEG signals from 23 Normal, 37 MCI, and 49 AD patients. Based on the conducted experiments, the authors reported classification accuracies of 83.3%, 91.7%, 79.1%, and 73.4% for normal vs. AD, normal vs. MCI, MCI vs. AD, and normal vs. MCI+AD, respectively. Sharma et al. [8] developed a system that considers a combination of various tasks on EEG signals. The authors used 8 manually extracted features with SVM classifier to classify the MCI and dementia patients. A total of 44 EEG recordings were used in the experimental work, and the authors achieved accuracies of 89.8% for Normal vs. MCI on the FTT, 87.9% for Normal vs. Dementia on the continuous performance test, and 88% for MCI vs. Dementia on the continuous performance test, respectively. Ieracitano et al. [9] converted EEG signals into a power spectral density image to detect dementia. The authors used a CNN approach in their proposed study. The adopted dataset comprises 63 AD, 63 MCI, and 63 Normal, and the highest-performing approach reported 83.3% on Normal-MCI-AD classification. Ieracitano et al. [10] also employed the same EEG data set as in reference [6] but exploited wavelet-based features together with bispectral features as input to a multilayer perceptron network. For the Normal-MCI-AD classification problem, the authors reported an 89.2% accuracy as their primary metric. Bi et al. [11] used short-time frequency spectral images and a deep convolutional Boltzmann machine for diagnosing AD. A dataset containing 4 subjects from the AD class, 4 from the MCI class, and 4 from the Normal class was used in the experimental work. A data augmentation method was considered to increase the number of constructed images to 12,000. The authors reported a 95.0% accuracy score for three-class classification. Musaeus et al. [12] proposed a compact method for classifying dementia, MCI, and normal subjects using resting-state EEG theta power. Employing group-wise analyses within EEG, authors observed elevated relative theta power in dementia and about 70-75% accuracy for Dementia vs. Normal using only electrophysiological markers. Pérez-Valero et al. [13] examined existing automated EEG-based approaches for the pre-symptomatic diagnosis of AD and MCI, including signal-processing pipelines for time-, frequency-, complexity-, or connectivity-based analyses, alongside various machine-learning algorithms, including support vector machines and deep networks. The performance evaluation used accuracy, sensitivity, specificity, and AUC, with values in the 70% to 95% range across the various assessment databases, but almost always lacked external validation. Sahu et al. [14] introduced a lightweight deep learning model for classifying EEG signals into Normal, MCI, and AD classes. The authors used three publicly available datasets in their experimental works. For datasets 1, 2 and 3, the authors reported 93.68%, 92.48% and 85.81% accuracy scores, respectively. Zolfaghari et al. [15] presented a system that integrates phase-locking value connectivity features with nonlinear attractor-based features derived from phase-space representations to capture both local and global brain dynamics. To extract dynamic and network properties, resting-state EEG recordings from 36 AD, 23 Dementia, and 29 normal subjects were pre-processed and analyzed. The features were later assessed through different classifiers using stratified 10-fold cross-validation. It was found that logistic regression achieved 81.0% accuracy for classifying dementia against normality, SVM reached 81.7% accuracy for differentiating AD from dementia, and gradient boosting achieved 82.9% accuracy for distinguishing between AD and normal classes.

In this work, we introduce an end-to-end EEG classification pipeline that leverages feature learning and knowledge distillation. Figure 1 illustrates the proposed pipeline. Rather than relying solely on handcrafted descriptors, the model learns discriminative representations directly from multichannel EEG segments using a feature extractor designed to capture complementary spatial, temporal, and spectral characteristics of the signal. The proposed system comprises three main parts: an adaptive feature-extraction backbone, a teacher classifier and a student classifier trained using teacher-guided losses trained under the teacher's guidance. As an initial step, the EEG signals are represented as a multichannel time series, and before being passed to the network, every channel is normalized independently using its own mean and standard deviation. The feature extractor is designed to consist of three branches. The first branch is a graph Fourier analysis.

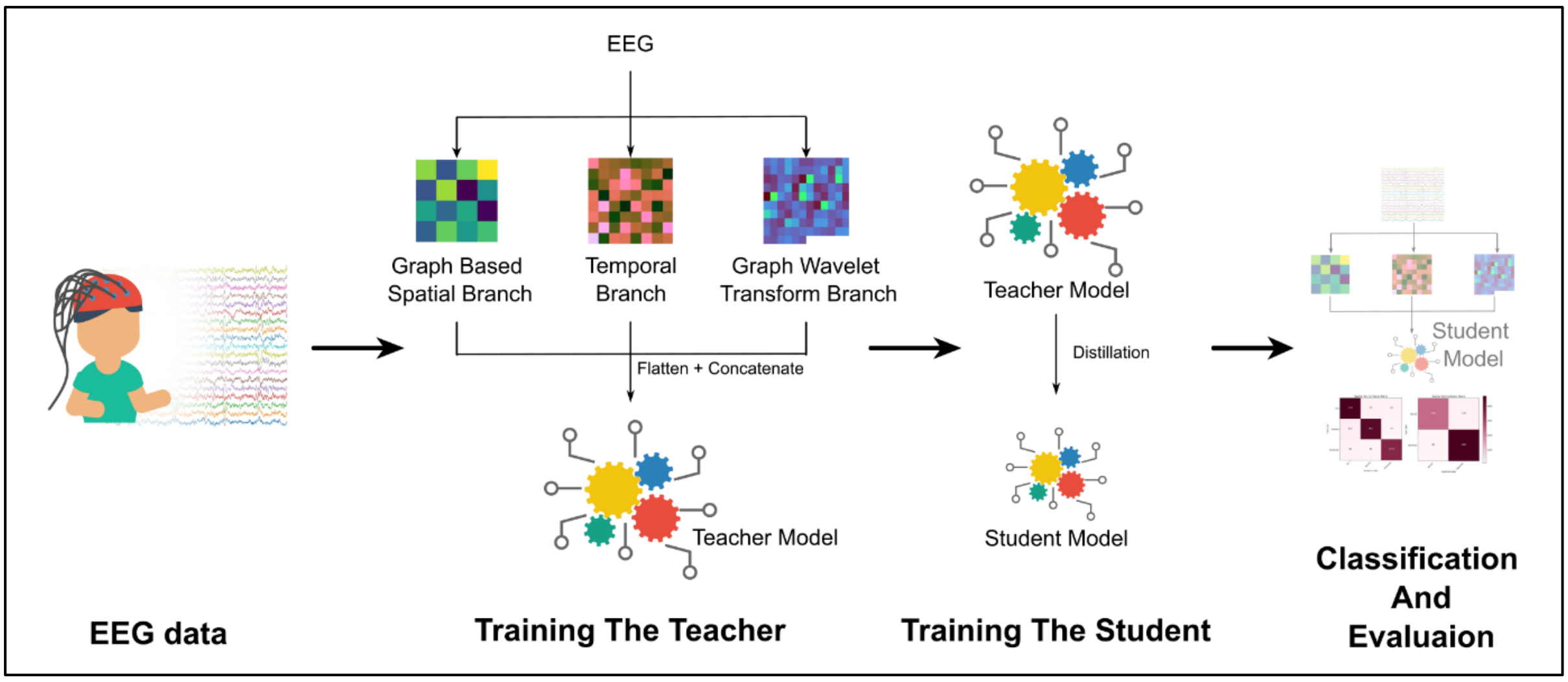

**Figure 1:** Illustration of the proposed method.

A sample-specific graph is constructed from the EEG channels by computing pairwise channel correlations, and a normalized graph Laplacian is derived from this connectivity structure. Chebyshev graph convolution is then applied to the graph to capture spatial dependencies among electrodes. The second module deals with the temporal aspect. In this part, the multi-channel EEG signal is passed through a series of 1-D convolutions along with batch normalization, non-linearity, and adaptive pooling. The aim of this temporal module is to detect short-range signal changes that can be useful in separating out different cognitive states. The third branch is a learnable graph wavelet transform module. In this stage, the graph structure derived from the EEG sample is again used, but this time the signal is analyzed in the graph spectral domain using wavelet-like filters defined at multiple learnable scales. This is achieved by projecting the signal onto the eigenbasis of the graph Laplacian and applying a Mexican hat filter in the spectral domain. The teacher-student learning scheme is utilized in our framework. A teacher network is designed as a multilayer perceptron used as the Teacher classifier. The role of the teacher network is to learn a robust decision boundary using the EEG features learned by our framework. At the same time, a residual multilayer network used as the Student classifier is designed as a series of residual fully connected blocks. The student network is not solely trained on the ground-truth labels; rather, it is encouraged to mimic the teacher network through a teacher-student learning process. The student network is optimized using a weighted sum of several losses, including individual cross-entropy losses, a knowledge distillation loss, and a feature-matching loss that matches the student’s projected latent-space representation with the intermediate representation learned by the teacher network. For performance evaluation, predictions from both teacher and student networks are examined; however, the student network is used as our main framework. The performance of our framework is measured by classification accuracy, confusion matrices, sensitivity, specificity, and F1-score.

The major contributions of this work can be summarized as follows:

1) Present a framework for end-to-end EEG classification that can learn spatial, temporal, and multiscale features from multichannel EEG data.
2) Introduce a teacher-student strategy of knowledge distillation, which enables the student model to learn from the teacher model.
3) Provide a full spectrum of the training procedure, evaluation, and analysis for the task of EEG-based classification.

# 2. Theoretical background of the proposed framework

The proposed framework is designed as an end-to-end EEG analysis system in which the process optimization is performed within the same framework. The model is designed to learn the EEG signal from multiple aspects rather than relying on a single aspect. This means that the spatial relationships among the EEG channels, the temporal information, and the structural information in the signal are learned together and used together during the classification process.

Let an EEG segment be represented as [16]:

$$X \in \mathbb{R}^{C \times T} \tag{1}$$

where $C$ denotes the number of EEG channels and $T$ denotes the number of temporal samples. Each row of $X$ corresponds to one channel and each column corresponds to a time sample.

## 2.1. Preprocessing

Before feature extraction, each EEG segment is normalized independently for each channel in a channel-by-time format [17]. This process is required to normalize the scales across different electrodes and stabilize the learning process. The normalized signal for the $c^{\text{th}}$ channel is expressed by:

$$\tilde{\mathbf{x}}_c = \frac{\mathbf{x}_c - \mu_c}{\sigma_c + \varepsilon} \tag{2}$$

where $\mathbf{x}_c$ denotes the raw signal of the $c^{\text{th}}$ channel, $\mu_c$ and $\sigma_c$ are the mean and standard deviation, and $\varepsilon$ is a small constant added for numerical stability. This normalization helps the model focus more on waveform structure and temporal variation than on absolute amplitude differences alone.

## 2.2. Graph-based spatial representation

For modeling inter-channel dependencies, the EEG channels are treated as nodes in a graph [18]. Rather than assuming a particular adjacency pattern, the graph is estimated directly from the signals using similarity measures between pairs of channels. The affinity matrix is defined as:

$$\mathrm{W}_{ij} = \left|\mathrm{corr}\left(\tilde{\mathrm{x}}_i, \tilde{\mathrm{x}}_j\right)\right| \tag{3}$$

where $W_{ij}$ represents the strength of the relationship between channels $i$ and $j$. Based on this matrix, the normalized graph Laplacian is given by [19]:

$$L = I - D^{-\frac{1}{2}} W D^{-\frac{1}{2}} \tag{4}$$

where $D$ is the degree matrix and $I$ is the identity matrix. Graph convolution is then performed using a Chebyshev polynomial approximation, which makes the filtering operation computationally efficient while still preserving localized graph structure [20]. The graph-filtered representation can be written as:

$$H_g = \sum_{k=0}^{K} T_k(L) X \Theta_k + b \tag{5}$$

where $T_k(\mathrm{L})$ is the $k^{\text{th}}$ Chebyshev polynomial of the Laplacian, $K$ is the polynomial order, $\Theta_k$ denotes the trainable filter weights, and b is the bias term. This branch enables the model to learn spatial relationships among electrodes rather than processing each channel as an isolated signal.

## 2.3. Temporal feature extraction

As EEG is naturally time-varying, temporal effects must also be modeled in an explicit form [21]. To achieve this, one-dimensional convolutions are employed in the time domain. The temporal filtering process can be written as follows:

$$h_f(t) = \phi\left(\sum_{c=1}^{C} \sum_{\tau=0}^{M-1} w_{f,c,\tau} \, x_c(t - \tau) + b_f\right) \tag{6}$$

where $w_{f,c,\tau}$ denotes the temporal kernel weights, $M$ is the kernel size, $b_f$ is the bias term, and $\phi(\cdot)$ is a nonlinear activation function. This stage is intended to capture local rhythmic activity, transient waveform changes, and short-term dependencies that may be diagnostically informative. After convolution, pooling is applied to summarize the temporal responses into a compact representation. In this way, the model preserves the dominant temporal patterns while reducing dimensionality before classification.

## 2.4. Multiscale spectral representation

In addition to spatial and temporal processing, the framework includes a multiscale spectral branch inspired by graph wavelet analysis [22]. EEG abnormalities do not always appear at a single temporal or structural scale, so it is useful to analyze the signal from multiple resolutions. If the graph Laplacian is decomposed as:

$$L = U \Lambda U^{\top}, \tag{7}$$

Then, a scale-dependent graph spectral filtering operation can be written as:

$$y_s = U \, g(s\Lambda) \, U^{\top} x, \tag{8}$$

where $g(\cdot)$ is the spectral kernel and $s$ is a learnable scale parameter. In the present framework, multiple scales are learned adaptively to retain both coarse and fine signal characteristics. This branch complements the graph and temporal branches by adding multiscale structural information to the representation.

## 2.5. Feature fusion and classification

The outputs of the graph-based, temporal, and multiscale branches are concatenated to form a unified feature vector [23],

$$\mathrm{z} = \left[ \mathrm{z}_g \;\parallel\; \mathrm{z}_t \;\parallel\; \mathrm{z}_w \right], \tag{9}$$

where $\mathrm{z}_g$, $\mathrm{z}_t$, and $\mathrm{z}_w$ denote the spatial, temporal, and multiscale feature vectors, respectively. The main reason for this fusion is that EEG patterns are rarely expressed through a single characteristic alone. Some abnormalities are better reflected in channel interactions, some in temporal evolution, and others in multiscale structure. Combining these viewpoints provides an enhanced representation. The combined representation is then fed into two separate branches for classification, which include the Teacher branch and the Student branch, with different internal architectures. While both branches classify on the same feature vector, the student branch learns under the guidance of the teacher branch.

Let the teacher and student logits be denoted by $\mathrm{p}^{(\mathrm{T})}$ and $\mathrm{p}^{(\mathrm{S})}$, respectively:

$$\mathrm{p}^{(T)} = f_T(\mathrm{z}), \qquad \mathrm{p}^{(S)} = f_S(\mathrm{z}). \tag{10}$$

The standard supervised objective is defined using cross-entropy loss,

$$\mathcal{L}_{CE} = -\sum_{i=1}^{N} \sum_{c=1}^{K} y_{ic} \log \hat{y}_{ic}, \tag{11}$$

where $y_{ic}$ is the ground-truth indicator and $\hat{y}_{ic}$ is the predicted probability for the class $c$.

## 2.6. Teacher-student optimization

To transfer the teacher’s decision structure to the student, a knowledge distillation loss is introduced based on softened class probabilities [24]:

$$\mathcal{L}_{\mathrm{KD}} = \mathrm{KL}\left(\mathrm{softmax}\left(\frac{\mathrm{p}^{(\mathrm{T})}}{\tau}\right) \parallel\parallel \mathrm{softmax}\left(\frac{\mathrm{p}^{(\mathrm{S})}}{\tau}\right)\right)\tau^2, \tag{12}$$

where $\tau$ is the temperature parameter and $\mathrm{KL}(\cdot)$ denotes the Kullback–Leibler divergence. This term encourages the student to mimic the softer output structure of the teacher rather than learning only from hard labels. In addition, a feature-matching term is used to align the latent representations of the two classifier branches:

$$\mathcal{L}_{FM} = \left\| \mathrm{f}_{proj}^{(S)} - \mathrm{f}^{(T)} \right\|_2^2, \tag{13}$$

where $\mathrm{f}_{proj}^{(S)}$ denotes the projected student feature and $\mathrm{f}^{(T)}$ denotes the teacher feature representation.

The full optimization objective is therefore written as:

$$\mathcal{L}_{total} = \lambda_T \mathcal{L}_{CE}^{(T)} + \lambda_S \mathcal{L}_{CE}^{(S)} + \lambda_{KD} \mathcal{L}_{KD} + \lambda_{FM} \mathcal{L}_{FM}, \tag{14}$$

where $\lambda_T$, $\lambda_S$, $\lambda_{KD}$, and $\lambda_{FM}$ control the contribution of each loss component. This combined objective helps the compact classifier learn from both the target labels and the teacher's richer decision behavior.

## 2.7 Dataset

The CAUEEG-Dementia dataset, collected at Chung-Ang University Hospital [1], was used in this study. A total of 1,379 EEG recordings were collected from 1,155 patients between 2012 and 2020. The recordings were obtained using a standard 21-channel montage. Nineteen scalp electrodes were placed according to the international 10–20 system, including Fp1, F3, C3, P3, O1, Fp2, F4, C4, P4, O2, F7, T3, T5, F8, T4, T6, Fz, Cz, and Pz. The left earlobe was used as reference. The recordings were performed on subjects resting comfortably, using analog band-pass filters set to 0.5-70 Hz and sampled at 200 samples/second with a commercial EEG system. The EEG signals were saved in EDF format, together with an events file and subject metadata. The disease labels were provided based on the patient's diagnosis, determined using standard comprehensive neurological and psychological testing and applying DSM-IV criteria for dementia and MCI. The CAUEEG-Dementia task focuses on three-class classification problems among the Normal, MCI, and Dementia classes and was built upon 1,187 recordings, each including 459 Normal, 417 MCI, and 311 dementia EEGs. Also, normal and abnormal classification tasks were performed using the CAUEEG-Dementia dataset. Figure 2 shows 5000 samples of the EEG channels for MCI, Normal, and Dementia samples, respectively.

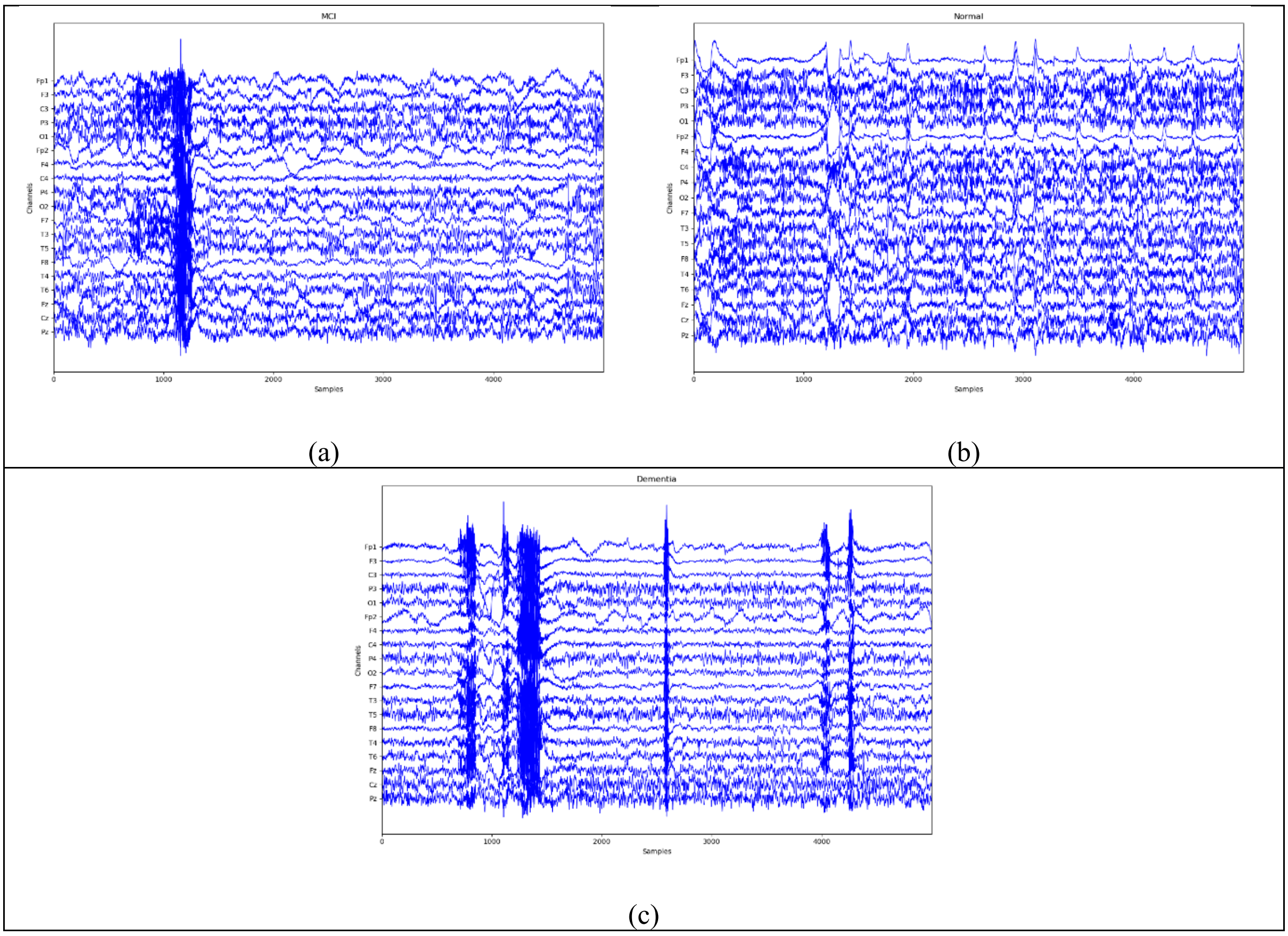

**Figure 2:** Sample EEG signals used in various channels and classes: a) MCI, b) Normal, and c) Dementia.

The dataset contained 36,646 EEG segments, including 13,604 MCI, 12,742 Normal, and 10,300 Dementia segments. For the original multiclass holdout evaluation, the training set contained 29,316 segments (10,883 MCI, 10,193 Normal, and 8,240 Dementia), while the test set contained 7,330 segments (2,721 MCI, 2,549 Normal, and 2,060 Dementia). The split was stratified according to the class labels. No resampling or class-weighted loss was used. The standard cross-entropy losses included label smoothing of 0.05. In the subject-based evaluation, the training set contained 29,309 segments (10,933 MCI, 10,270 Normal, and 8,106 Dementia), and the test set contained 7,337 segments (2,671 MCI, 2,472 Normal, and 2,194 Dementia). All segments from the same subject were retained in a single subset. The Teacher and Student models were trained together within each run and therefore used the same data partition and random seed. Ten matched runs were performed using seeds 42, 52, 62, 72, 82, 92, 102, 112, 122, and 132. The run-wise results were paired when conducting the statistical analysis reported in Table 5. Each segment contained 5,000 samples from 19 EEG channels, corresponding to 25 seconds at a sampling frequency of 200 Hz. The number of segments differed among subjects because the original EEG recordings had different durations. In total, 36,646 segments were obtained from 1,187 recordings.

# 3. Experimental Results

The proposed framework was implemented in Python using PyTorch. The dataset was divided into training and test sets using a holdout strategy, with 80% of the EEG recordings used for training and the remaining 20% used for testing. In addition to the original evaluation, a subject-based holdout split was performed for a multiclass classification task. The subjects were divided into training and test sets using an 80/20 ratio. All segments from a given subject were assigned to only one subset, preventing subject overlap between training and testing. This evaluation was included to provide a more realistic estimate of performance on previously unseen subjects. Before the training process, each EEG signal sample was arranged in a channel x time format, where individual channel samples were independently z-normalized to mitigate differences in electrode amplitudes and to normalize the input signal. The feature learning portion of the architecture was built using three separate branches that attempted to capture different aspects of the signal at once. First, a branch was created to identify inter-channel dependencies by creating a graph based on correlations between EEG channels. On the created graph, a graph Chebyshev convolution layer was utilized, where 1 input feature per channel, 16 output channels, and a polynomial degree equal to 3 were used. Next, a temporal pattern learner branch was created using two sequential one-dimensional convolutional layers with 64 filters and a kernel size of 3, followed by the batch normalization layer and ReLU activation.

Next, an adaptive average pooling layer produced a temporal feature vector of the 64-dimensional size. The third branch was designed to learn multiscale features through graph wavelet transformation, using 6 learned scales on 19 EEG channels, resulting in 114 graph wavelet features. The classification architecture was developed under the teacher-student paradigm. The teacher neural network was trained using a more powerful multi-layer perceptron with two layers (256 and 128), GELU activation [31], batch normalization, and a dropout probability of 0.20. In turn, the student model was built being smaller than the teacher one and was based on residual fully connected blocks with hidden dimensions of 128 and 64. The projection layer was added to the student branch to match the intermediate representation to the teacher network features during training. Both branches were provided with the learned feature vector as input data.

For training, AdamW optimizer [32] with a learning rate of $1\times10-3$, weight decay of $1\times10-4$, and a batch size of 32 over 60 epochs was used. The training procedure utilized the StepLR scheduler with a step size of 20 and a decay factor of 0.5. The final loss function was calculated as a weighted sum of the losses for the teacher cross-entropy, student cross-entropy, knowledge distillation, and feature matching, with the respective weights of 0.30, 0.35, 0.25, and 0.10, respectively. The distillation process used the temperature value of 3.0 and the label smoothing of 0.05 for the calculation of the classification loss. The performance of the model was measured by the accuracy, sensitivity, specificity, and F1-score [25].

## 3.1. Multiclass classification task

As shown in Figure 3, the model learns quickly in the initial stages and gradually reaches a performance plateau. In the accuracy chart, both training and test accuracy increase over time. This is a good sign that the model can learn significant patterns from the data. Although test accuracy changes significantly in the initial stages of training, it stabilizes after about 30-40 epochs and remains close to training accuracy. This implies that the model has no major overfitting issues. In the loss chart, it is clear that the training and test losses are reducing over time. This is a good sign that the training process is working effectively. The training loss is decreasing smoothly over time, whereas the test loss is inconsistent, especially in the initial stages of training. However, it is clear that the test loss is also reducing over time. In the later stages of training, the difference between training and test loss is small.

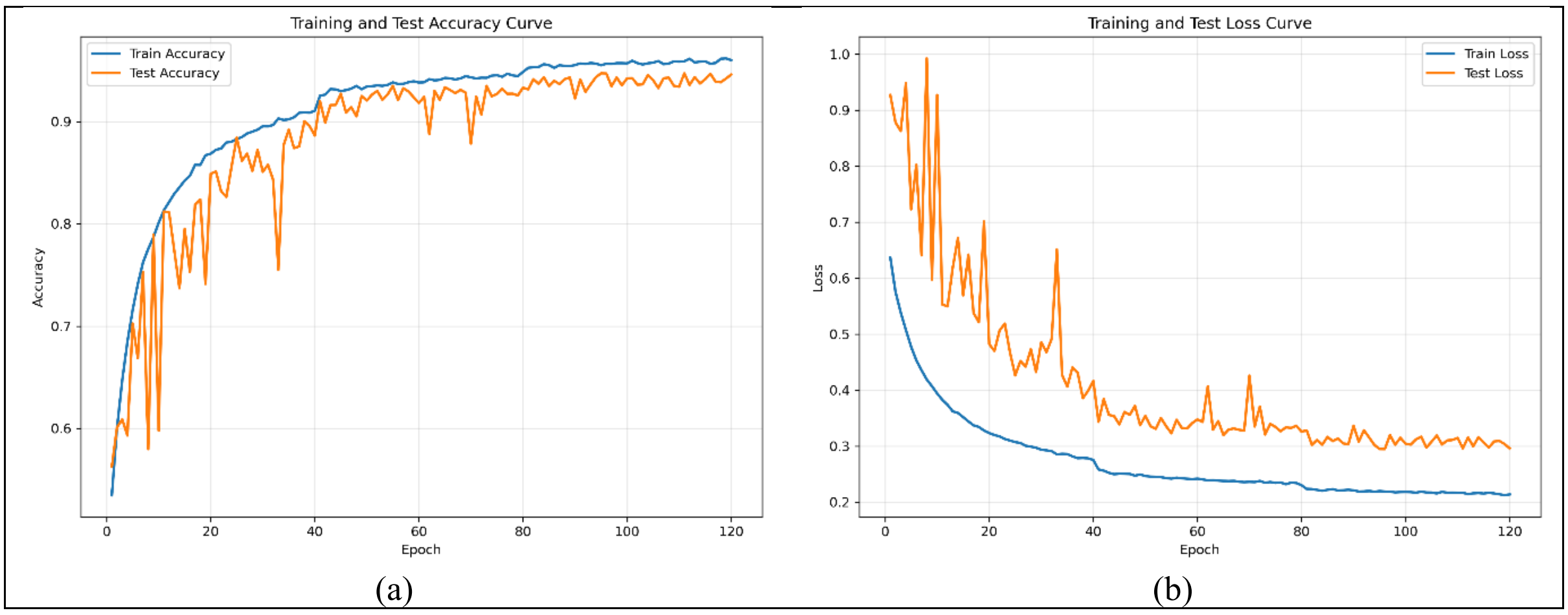

**Figure 3:** a) Training and test accuracy curves for a multiclass classification task, b) Training and test loss curves for a multiclass classification task.

Figure 4 compares the confusion matrices of the teacher and student models on the test set, showing similar classification performance. In both matrices, the largest values lie on the diagonal, indicating that many samples are classified correctly for each class: MCI, Normal, and Dementia, respectively. For the teacher model, we have 2587, 2402, and 1971 for the MCI, Normal, and Dementia classes, respectively. For the student model, we have 2562, 2406, and 1976 for the MCI, Normal, and Dementia classes, respectively. This indicates that the student model's performance is similar to that of the teacher model, with only a few differences. The values on the diagonals of the matrices indicate that the MCI and Normal classes have a higher number of misclassifications, whereas fewer misclassifications occur for the Dementia class. There are also a few misclassifications: MCI class samples are misclassified as Normal and Dementia classes, and Normal class samples are misclassified as MCI class. Similar misclassifications can also be seen in the student model, indicating that both models misclassify samples in a similar region of the class space.

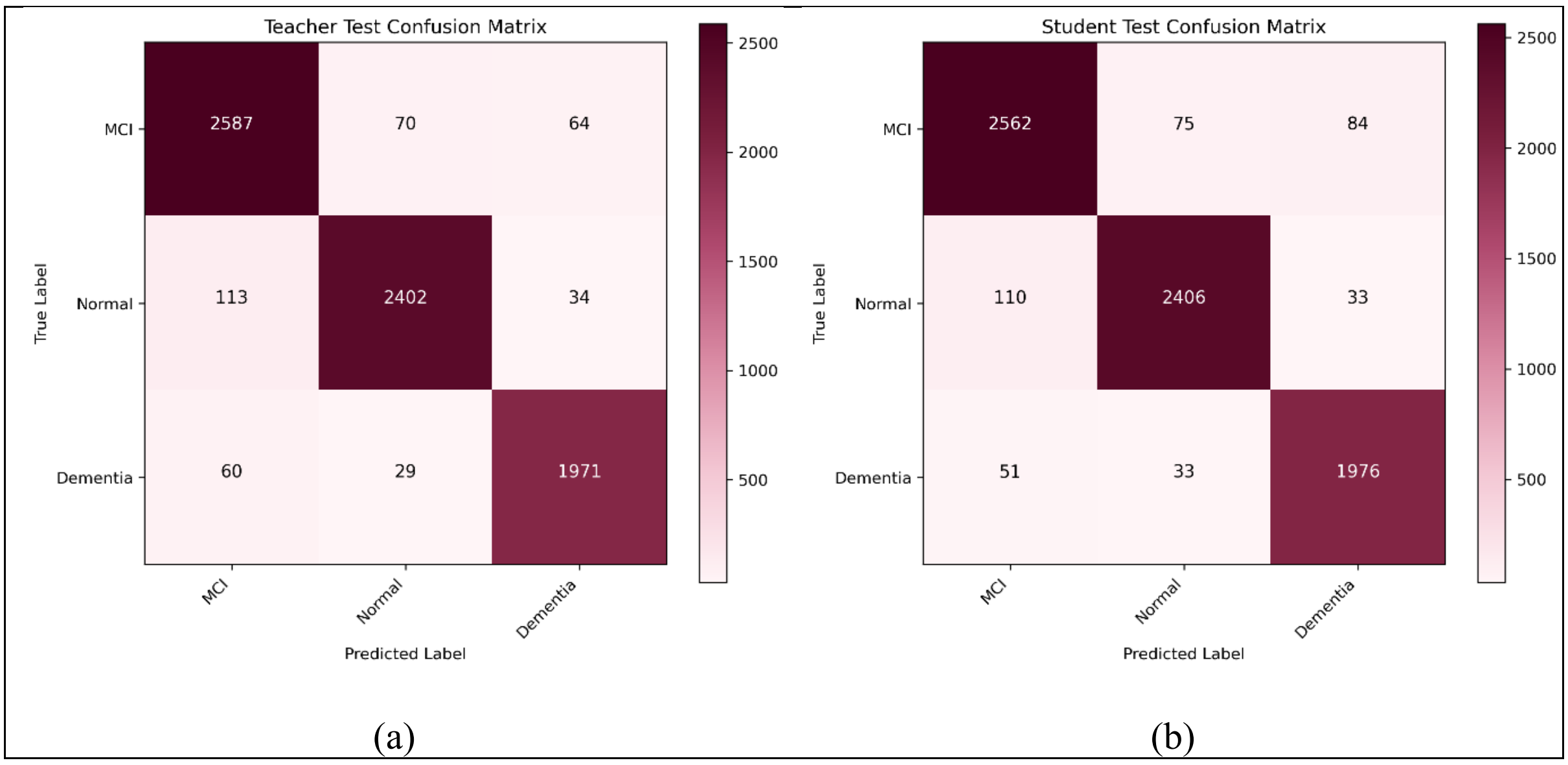

**Figure 4:** Obtained confusion matrices for multiclass classification task, a) Teacher model test set confusion matrix, b) Student model test set confusion matrix.

Figure 5 presents the Receiver Operating Characteristic (ROC) and precision–recall (PR) curves obtained for the multiclass classification task on the test set. As seen in Figure 5, the teacher model results are given in panels (a) and (b), and the student model results are shown in panels (c) and (d). For both models, the curves remain close to the upper-left region of the ROC space and maintain high precision across a broad range of recall values in the PR plots, indicating that the three classes are effectively separated. The teacher model shows a slight superiority, particularly with the Normal and Dementia datasets; however, the student follows a very similar pattern. This similarity suggests that the distillation method retains most of the discrimination information learned by the teacher. The plots confirm the results and show that the student still achieves good classification results with only minor losses.

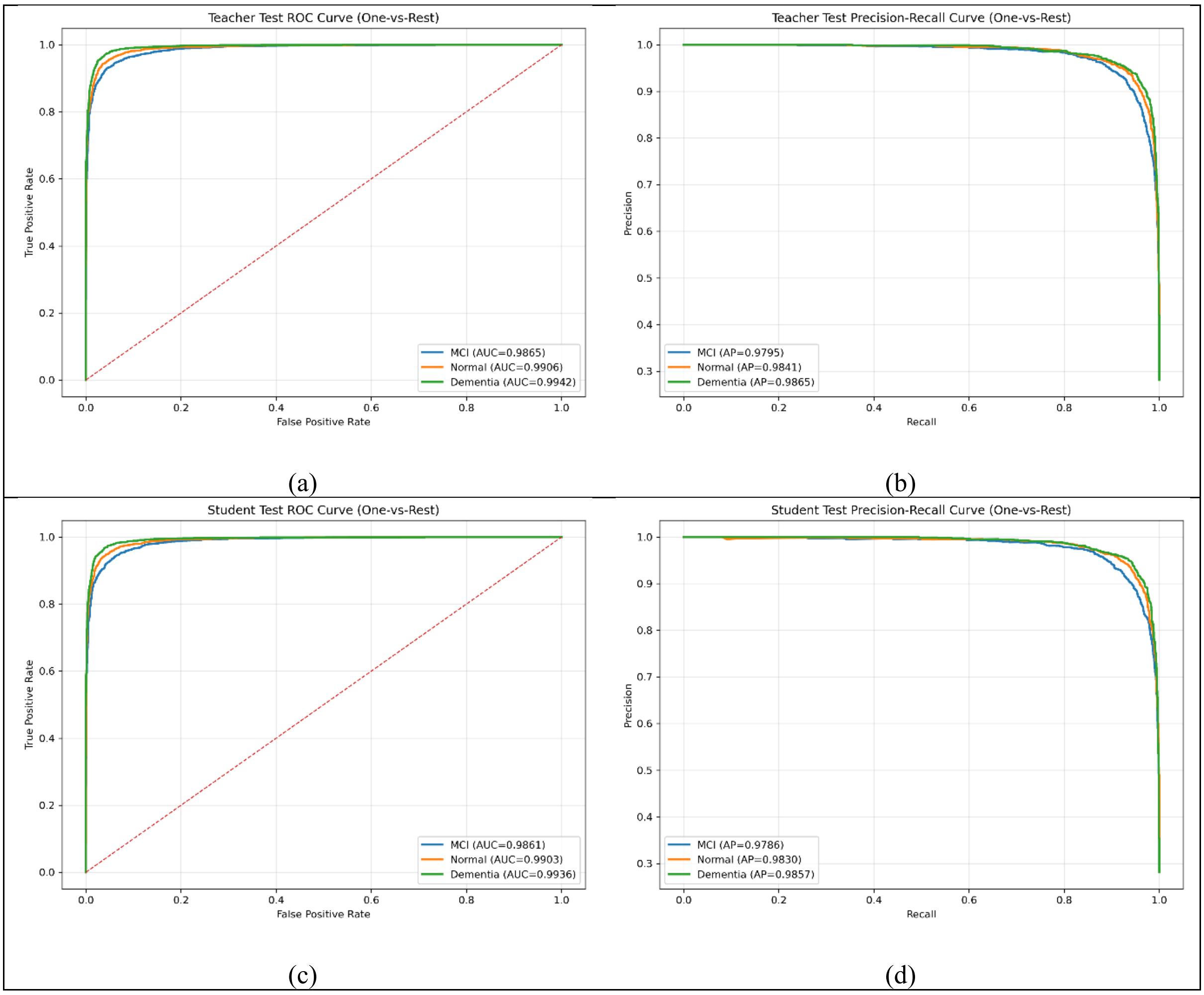

**Figure 5:** Obtained ROC and PR curves for the multiclass classification task, a) Teacher model test set ROC curve, b) Teacher model test set PR curve, c) Student model test set ROC curve, d) Student model test set PR curve.

Table 1 highlights the results of the classification obtained by Teacher and Student models in 10 experiments, with each experiment having its own unique seed value. From Table 1 above, it is clear that the Teacher and Student models have almost similar performance measures for all evaluation metrics used. For instance, the average accuracy obtained for the Teacher model is $0.9494 \pm 0.0035$, while that for the Student model is $0.9488 \pm 0.0031$. The same trend can be observed with respect to sensitivity, recall, precision and f-measure, where the difference is negligible. As for the specificity measure, the same trend is observed; the Teacher model has $0.9744 \pm 0.0017$, while the Student model has $0.9741 \pm 0.0015$. Another important observation that can be made from Table 1 is the low values of standard deviations across all evaluation measures. Although the average results of the Teacher model are slightly higher in most cases, the Student model performs better in some individual runs. Specifically, for seeds 72, 82, 92, and 102, the Student model outperforms the Teacher model on at least some evaluation criteria. In the case of seed 72, for example, the Student model has higher values in accuracy, sensitivity, specificity, precision, and F1-score, except for specificity, which remains the same. For seed 82, the Student model performs better in terms of accuracy, sensitivity, specificity, precision, and F1-score. In the case of seed 92, the Student model has slightly higher accuracy, specificity, precision, and F1-score, except for sensitivity and recall, which remain the same. For seed 102, the Student model performs better in terms of accuracy, specificity, precision, and F1 Score.

**Table 1:** Classification performance of the Teacher and Student models over 10 independent runs for a multiclass classification task.

| Run | Seed | Model | Accuracy | Sensitivity | Specificity | Recall | Precision | F1-score |
|---|---|---|---|---|---|---|---|---|
| **1** | 42 | Teacher | 0.9505 | 0.9511 | 0.9748 | 0.9511 | 0.9513 | 0.9512 |
| **1** | 42 | Student | 0.9479 | 0.9486 | 0.9736 | 0.9486 | 0.9483 | 0.9484 |
| **2** | 52 | Teacher | 0.9509 | 0.9516 | 0.9752 | 0.9516 | 0.9512 | 0.9514 |
| **2** | 52 | Student | 0.9497 | 0.9500 | 0.9746 | 0.9500 | 0.9500 | 0.9500 |
| **3** | 62 | Teacher | 0.9461 | 0.9471 | 0.9730 | 0.9471 | 0.9452 | 0.9462 |
| **3** | 62 | Student | 0.9458 | 0.9466 | 0.9729 | 0.9466 | 0.9451 | 0.9459 |
| **4** | 72 | Teacher | 0.9536 | 0.9535 | 0.9766 | 0.9535 | 0.9535 | 0.9535 |
| **4** | 72 | Student | 0.9538 | 0.9538 | 0.9766 | 0.9538 | 0.9539 | 0.9538 |
| **5** | 82 | Teacher | 0.9479 | 0.9479 | 0.9736 | 0.9479 | 0.9484 | 0.9482 |
| **5** | 82 | Student | 0.9505 | 0.9509 | 0.9750 | 0.9509 | 0.9505 | 0.9507 |
| **6** | 92 | Teacher | 0.9416 | 0.9425 | 0.9708 | 0.9425 | 0.9406 | 0.9415 |
| **6** | 92 | Student | 0.9419 | 0.9425 | 0.9709 | 0.9425 | 0.9409 | 0.9417 |
| **7** | 102 | Teacher | 0.9494 | 0.9487 | 0.9740 | 0.9487 | 0.9516 | 0.9501 |
| **7** | 102 | Student | 0.9497 | 0.9486 | 0.9742 | 0.9486 | 0.9517 | 0.9501 |
| **8** | 112 | Teacher | 0.9492 | 0.9499 | 0.9745 | 0.9499 | 0.9490 | 0.9494 |
| **8** | 112 | Student | 0.9490 | 0.9497 | 0.9743 | 0.9497 | 0.9488 | 0.9492 |
| **9** | 122 | Teacher | 0.9518 | 0.9526 | 0.9757 | 0.9526 | 0.9522 | 0.9524 |
| **9** | 122 | Student | 0.9492 | 0.9501 | 0.9743 | 0.9501 | 0.9496 | 0.9499 |
| **10** | 132 | Teacher | 0.9528 | 0.9525 | 0.9760 | 0.9525 | 0.9535 | 0.9530 |
| **10** | 132 | Student | 0.9503 | 0.9499 | 0.9748 | 0.9499 | 0.9513 | 0.9506 |
| | | **Teacher** | **0.9494 ± 0.0035** | **0.9497 ± 0.0033** | **0.9744 ± 0.0017** | **0.9497 ± 0.0033** | **0.9497 ± 0.0041** | **0.9497 ± 0.0036** |
| | | **Student** | **0.9488 ± 0.0031** | **0.9491 ± 0.0029** | **0.9741 ± 0.0015** | **0.9491 ± 0.0029** | **0.9490 ± 0.0037** | **0.9490 ± 0.0032** |

## 3.2. Binary classification task

We also conducted experiments on a binary classification task in which the Normal class was distinguished from a combined abnormal class comprising the MCI and Dementia categories [29]. Figure 6 shows that the model again learns effectively in this simplified setting. In the accuracy plot, both training and test accuracies increase rapidly in the early epochs and then gradually level off, indicating that the model successfully separates the two classes. Although the test accuracy shows some fluctuations in the beginning, it becomes more stable as training progresses and remains close to the training accuracy in the later epochs. A similar pattern is seen in the loss curves. In both cases, there is a decrease in loss as training takes place, showing that the model is improving through training. The training curve shows a steady decline in loss, while the test curve shows more variation in the earlier epochs but still keeps declining with more epochs. The modest difference between the two curves suggests generalization without overfitting for binary classification.

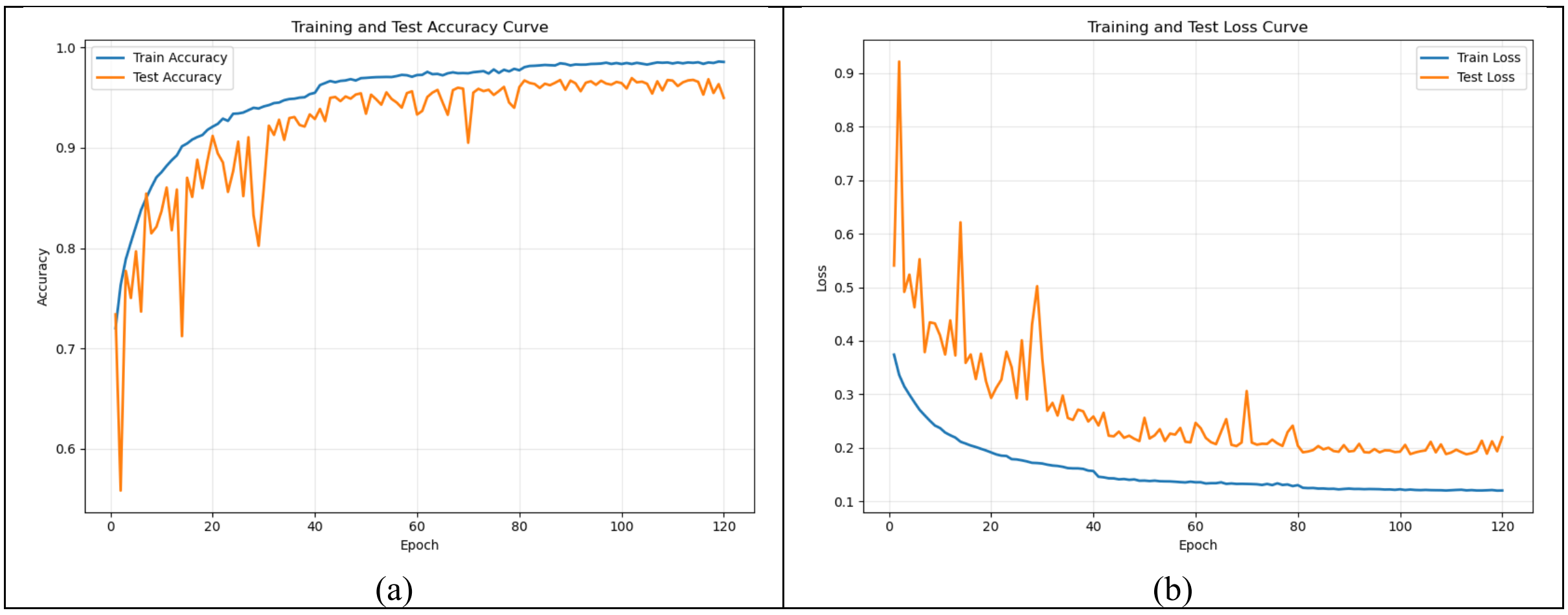

**Figure 6:** a) Training and test accuracy curves for the binary classification task, b) Training and test loss curves for the binary classification task.

As shown in Figure 7, these are the confusion matrices used in the binary classification problem where MCI and Dementia are combined into one abnormal group. For both confusion matrices, most of the predictions lie along the diagonal, which suggests that the models can effectively classify Normal and Abnormal instances. For the Teacher model, 2406 Normal samples and 4696 Abnormal samples are correctly classified, while 143 Normal samples are predicted as Abnormal and 85 Abnormal samples are predicted as Normal. For the Student model, 2430 Normal samples and 4676 Abnormal samples have been classified correctly, whereas 119 Normal samples have been misclassified as Abnormal and 105 Abnormal samples have been misclassified as Normal. Comparing the two matrices, we see that the Student model is slightly more accurate at identifying the Normal class, as more Normal samples are classified correctly and fewer Abnormal samples are misclassified as Normal. The Teacher model has a slight advantage in identifying abnormal classes, as fewer Abnormal samples are misclassified as Normal.

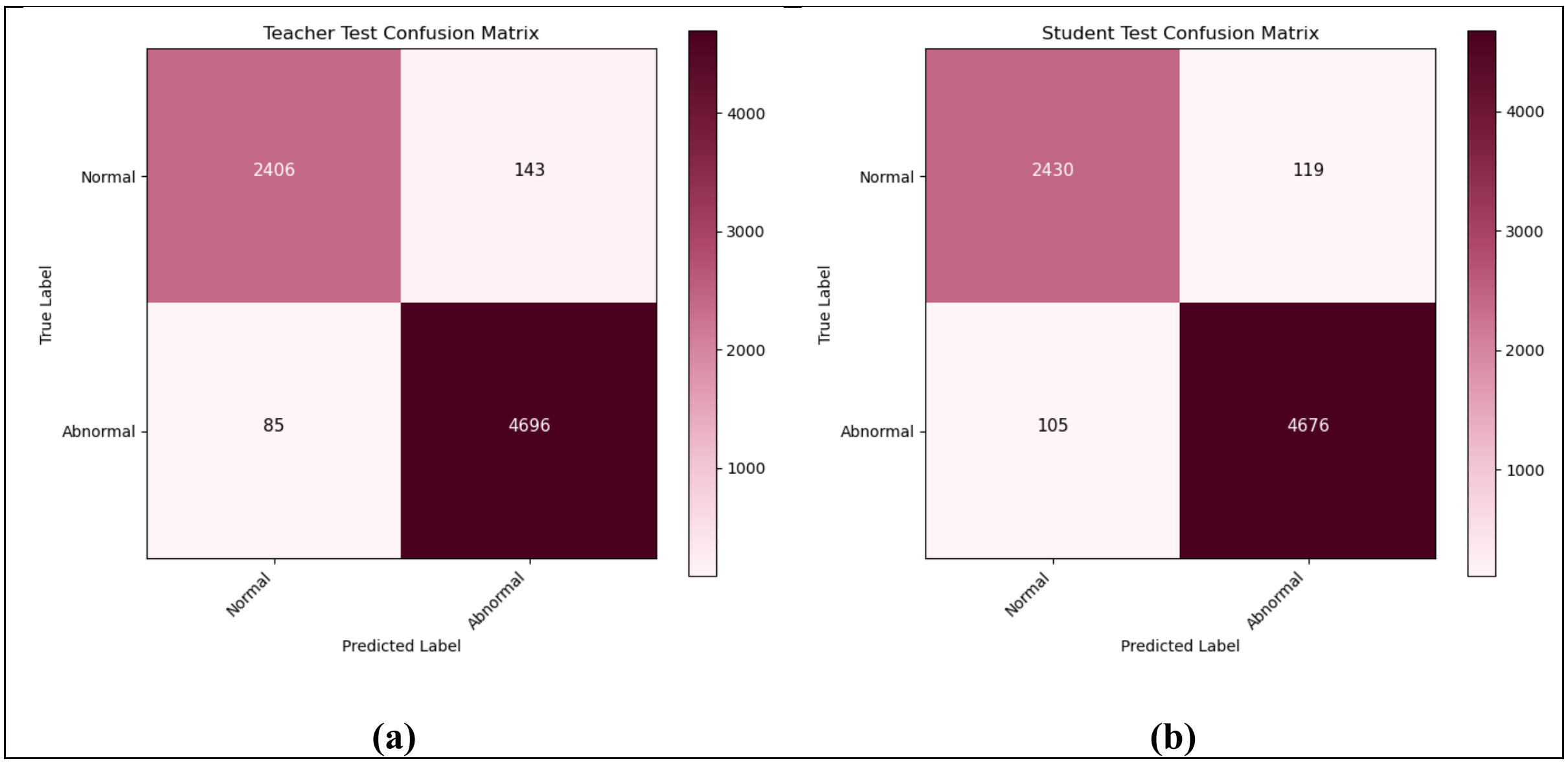

**Figure 7:** Obtained confusion matrices for the binary classification task, a) Teacher model test set confusion matrix, b) Student model test set confusion matrix.

Table 2 presents the binary classification results from a single run corresponding to the confusion matrices in Figure 7. In this run, the Teacher and Student models achieved accuracies of 0.9689 and 0.9694, respectively. These values support the confusion-matrix analysis and are not the main summary of binary classification performance. The results averaged over 10 runs are reported separately in Table 3.

**Table 2:** Classification performance of the Teacher and Student models on the binary classification task.

| Model | Accuracy | Sensitivity | Specificity | Recall | Precision | F1-score |
| --- | --- | --- | --- | --- | --- | --- |
| **Teacher Test** | 0.9689 | 0.9822 | 0.9439 | 0.9822 | 0.9704 | 0.9763 |
| **Student Test** | 0.9694 | 0.9780 | 0.9533 | 0.9780 | 0.9752 | 0.9766 |

As can be seen from Figure 8, the ROC and PR curves are also included for the binary classification problem on the test set. The results pertaining to the teacher model are shown in panels (a) and (b), whereas panels (c) and (d) contain the results for the student model. Both in these settings, the ROC curves show an abrupt rise towards the top left-hand side of the plot, and the PR curves are also high throughout almost all of the recall domain. Here too, the teacher model shows a marginal superiority in terms of AUC and AP scores; however, the student model has a trajectory that is quite similar.

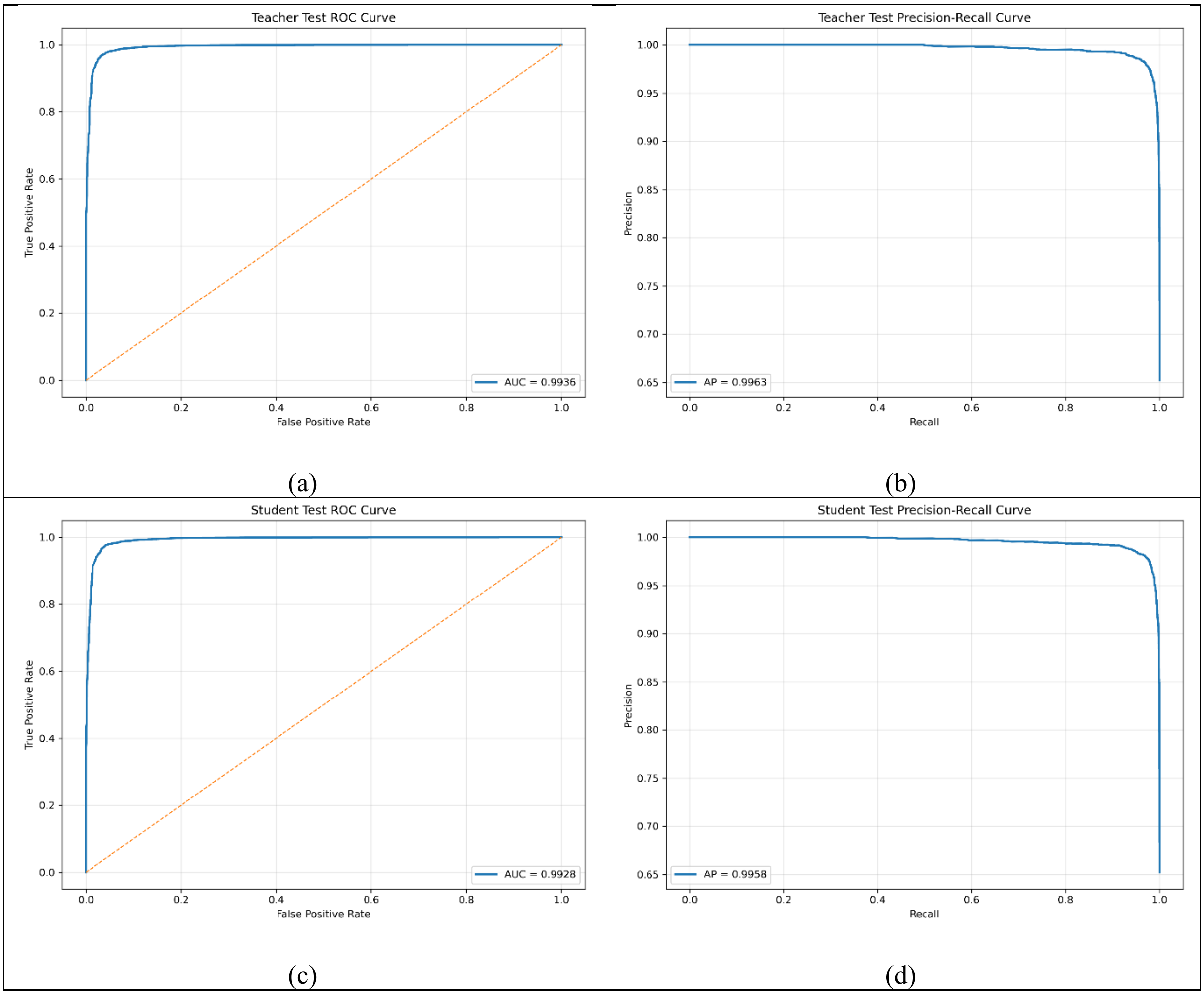

**Figure 8:** Obtained ROC and PR curves for binary classification task, a) Teacher model test set ROC curve, b) Teacher model test set PR curve, c) Student model test set ROC curve, d) Student model test set PR curve.

Table 3 presents the primary binary classification results averaged over 10 runs with different random seeds. The Teacher model achieved a mean accuracy of 0.9595 ± 0.0029, while the Student model achieved 0.9589 ± 0.0029. The corresponding mean F1-scores were 0.9691 ± 0.0022 and 0.9686 ± 0.0022. The small standard deviations indicate that the results were consistent across the 10 runs. Although the single-run results in Table 2 are higher, the values in Table 3 provide a more reliable summary of overall binary classification performance.

**Table 3:** Classification performance of the Teacher and Student models over 10 independent runs for the binary classification task.

| Run | Seed | Model | Accuracy | Sensitivity | Specificity | Recall | Precision | F1-score |
|---|---|---|---|---|---|---|---|---|
| **1** | 42 | Teacher | 0.9532 | 0.9751 | 0.9121 | 0.9751 | 0.9542 | 0.9645 |
| **1** | 42 | Student | 0.9546 | 0.9676 | 0.9302 | 0.9676 | 0.9629 | 0.9653 |
| **2** | 52 | Teacher | 0.9577 | 0.9728 | 0.9294 | 0.9728 | 0.9627 | 0.9677 |
| **2** | 52 | Student | 0.958 | 0.9661 | 0.9427 | 0.9661 | 0.9694 | 0.9677 |
| **3** | 62 | Teacher | 0.9584 | 0.9776 | 0.9223 | 0.9776 | 0.9594 | 0.9684 |
| **3** | 62 | Student | 0.9566 | 0.9711 | 0.9294 | 0.9711 | 0.9627 | 0.9669 |
| **4** | 72 | Teacher | 0.9606 | 0.9736 | 0.9361 | 0.9736 | 0.9662 | 0.9699 |
| **4** | 72 | Student | 0.9606 | 0.9697 | 0.9435 | 0.9697 | 0.9699 | 0.9698 |
| **5** | 82 | Teacher | 0.9596 | 0.9808 | 0.92 | 0.9808 | 0.9583 | 0.9694 |
| **5** | 82 | Student | 0.9576 | 0.9766 | 0.9219 | 0.9766 | 0.9591 | 0.9678 |
| **6** | 92 | Teacher | 0.9611 | 0.9753 | 0.9345 | 0.9753 | 0.9654 | 0.9703 |
| **6** | 92 | Student | 0.9618 | 0.9699 | 0.9466 | 0.9699 | 0.9715 | 0.9707 |
| **7** | 102 | Teacher | 0.9603 | 0.9703 | 0.9415 | 0.9703 | 0.9689 | 0.9696 |
| **7** | 102 | Student | 0.9587 | 0.9684 | 0.9404 | 0.9684 | 0.9682 | 0.9683 |
| **8** | 112 | Teacher | 0.9636 | 0.9782 | 0.9361 | 0.9782 | 0.9663 | 0.9722 |
| **8** | 112 | Student | 0.9619 | 0.9745 | 0.9384 | 0.9745 | 0.9674 | 0.9709 |
| **9** | 122 | Teacher | 0.9584 | 0.9642 | 0.9474 | 0.9642 | 0.9718 | 0.968 |
| **9** | 122 | Student | 0.9561 | 0.9609 | 0.947 | 0.9609 | 0.9715 | 0.9661 |
| **10** | 132 | Teacher | 0.9625 | 0.9793 | 0.931 | 0.9793 | 0.9638 | 0.9715 |
| **10** | 132 | Student | 0.9634 | 0.9755 | 0.9408 | 0.9755 | 0.9686 | 0.9721 |
| | | Teacher | **0.9595 ± 0.0029** | **0.9747 ± 0.0049** | **0.9310 ± 0.0105** | **0.9747 ± 0.0049** | **0.9637 ± 0.0052** | **0.9691 ± 0.0022** |
| | | Student | **0.9589 ± 0.0029** | **0.9700 ± 0.0047** | **0.9381 ± 0.0083** | **0.9700 ± 0.0047** | **0.9671 ± 0.0042** | **0.9686 ± 0.0022** |

A subject-based holdout splitting was carried out where 80% of the subjects are in the training dataset while the rest 20% are in the test set. All the EEG segment of the same subject is placed on one subset to avoid any data leakage between the training and the testing datasets. The confusion matrix of the teacher model and the student model is shown in Figure 9. The performance of the teacher model is measured to have 80.81% of accuracy, 80.61% sensitivity, 90.35% specificity, 80.81% of precision, and an F1 score of 80.69%. The performance of the student model is measured to have 84.57% of accuracy, 84.48% sensitivity, 92.27% specificity, 84.49% of precision, and an F1 score of 84.48%.

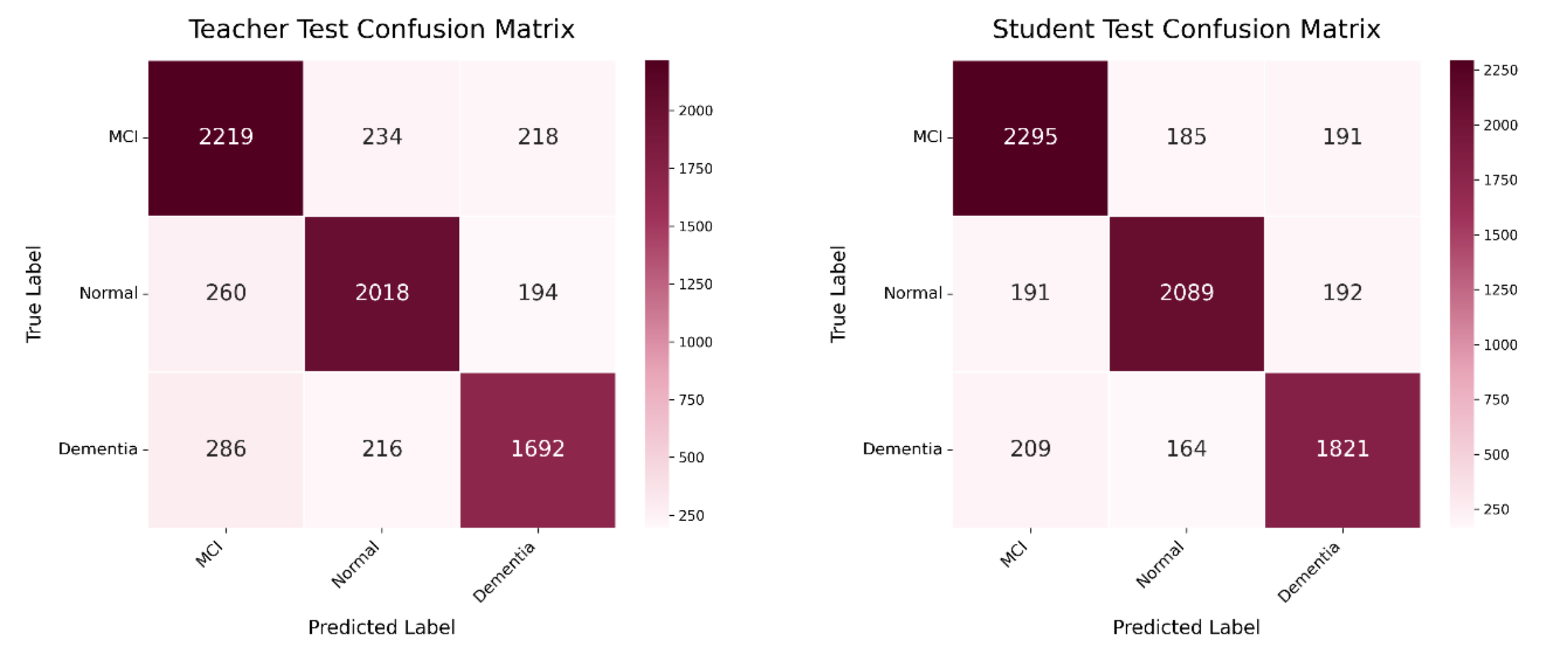

(a) (b)

**Figure 9:** Obtained confusion matrices for the multiclass classification task for subject based split, a) Teacher model test set confusion matrix, b) Student model test set confusion matrix.

## 3.3. Ablation studies

In the ablation study, the full multiclass model was first used as a reference, and then each of its major components was removed individually to assess its contribution to the final result [26]. The full configuration, denoted GFT_TEMP_GWT_TCE_SCE_KD_FM, contains all three feature-extraction branches and three training losses. Specifically, GFT represents the graph-based feature branch with Chebyshev order 3 and output dimension 16, TEMP represents the temporal convolutional branch with 64 filters and kernel size 3, and GWT represents the graph wavelet branch with 6 learnable scales, which generates $19 * 6 = 114$ features in total. Finally, these three branches are concatenated before the classification layer. On the other hand, in terms of optimization, TCE denotes the teacher cross-entropy loss with weight 0.30, SCE denotes the student cross-entropy loss with weight 0.35, KD denotes the knowledge distillation loss with temperature 3.0 and weight 0.25, and FM denotes the feature matching loss with weight 0.10. The remaining training settings were kept fixed across all ablation runs, including 60 epochs, learning rate 1e-3, weight decay 1e-4, batch size 32, step size 20, gamma 0.5, and label smoothing 0.05. Table 4 shows the ablation experiments and the obtained performance evaluation metrics. Each row in the ablation table corresponds to a slightly modified version of this full setting. The model named noGFT_TEMP_GWT_TCE_SCE_KD_FM removes only the GFT branch, so the model is trained without graph Fourier-type features. GFT_noTEMP_GWT_TCE_SCE_KD_FM removes the temporal branch, meaning that only the graph-based branches remain. GFT_TEMP_noGWT_TCE_SCE_KD_FM removes the graph wavelet branch. GFT_TEMP_GWT_TCE_SCE_noKD_FM keeps the full architecture but disables the distillation loss, allowing the effect of KD to be tested directly. GFT_TEMP_GWT_TCE_SCE_KD_noFM keeps everything except feature matching. The version GFT_TEMP_GWT_noTCE_SCE_noKD_noFM is the student-only setting, where only the student cross-entropy loss is used and all teacher-guided losses are removed. In this way, the table not only compares different feature combinations but also shows how much the distillation strategy itself contributes to the final multiclass classification performance.

**Table 4:** Classification performance of the student model with various combinations.

| Experiment | Accuracy | Sensitivity | Specificity | F1-score |
| --- | --- | --- | --- | --- |
| **GFT_TEMP_GWT_TCE_SCE_KD_FM** | 0.9538 | 0.9538 | 0.9766 | 0.9538 |
| **noGFT_TEMP_GWT_TCE_SCE_KD_FM** | 0.9281 | 0.9275 | 0.9634 | 0.9283 |
| **GFT_noTEMP_GWT_TCE_SCE_KD_FM** | 0.3712 | 0.3333 | 0.6667 | 0.1805 |
| **GFT_TEMP_noGWT_TCE_SCE_KD_FM** | 0.9311 | 0.9299 | 0.9647 | 0.9316 |
| **GFT_TEMP_GWT_TCE_SCE_noKD_FM** | 0.9505 | 0.9502 | 0.9749 | 0.9505 |
| **GFT_TEMP_GWT_TCE_SCE_KD_noFM** | 0.9349 | 0.9345 | 0.9669 | 0.9353 |
| **GFT_TEMP_GWT_noTCE_SCE_noKD_noFM** | 0.9502 | 0.9496 | 0.9747 | 0.9502 |

Table 4 presents the ablation results. The full model achieved an accuracy of 0.9538 and an F1-score of 0.9502. Removing the GFT branch reduced the accuracy to 0.9281, while removing the GWT branch resulted in an accuracy of 0.9311. This represents a reduction of 2.57 and 2.27 percentage points, respectively. The largest improvement was seen when excluding the temporal branch from the classifier. This caused the classifier's accuracy to fall to 0.3712 and its F1 to fall to 0.1805. Thus, the temporal branch is an essential part of the feature extraction algorithm. While the graph branches cannot classify on their own, they improve classification when combined with the temporal component.

Removing the knowledge distillation loss slightly reduced the accuracy and F1-score from 0.9538 to 0.9505. The student-only configuration achieved 0.9502 for both measures. These results show that most of the classification performance comes from the multi-branch feature extractor and supervised student training. Knowledge distillation provides a modest additional improvement under the current training settings. Removing feature matching caused a larger decrease in accuracy, from 0.9538 to 0.9349, suggesting that feature-level guidance also contributes to the final result. The full-model’s accuracy of 0.9538 in Table 4 was obtained from the reference run used for the controlled ablation experiments. In contrast, the 0.9488 accuracy reported in the main evaluation is the mean student accuracy over 10 independent runs. Therefore, these two values represent different evaluation summaries and should not be compared directly.

## 3.4. Temporal occlusion sensitivity analysis

A temporal occlusion analysis was used to examine how the model output changed when different time intervals of the input EEG were masked. A fixed-length window was moved systematically along the temporal axis. At each position, the samples within the window were masked across all channels, and the change in the predicted class score was recorded. A larger decrease indicates that the model is more sensitive to the information contained in that time interval [27, 28].

This analysis provides an input-level measure of temporal sensitivity. It does not directly explain the fused 194-dimensional feature vector or determine the contribution of each feature-extraction branch. The resulting maps should therefore not be interpreted as internal feature attributions, electrode-specific explanations, or clinical biomarkers.

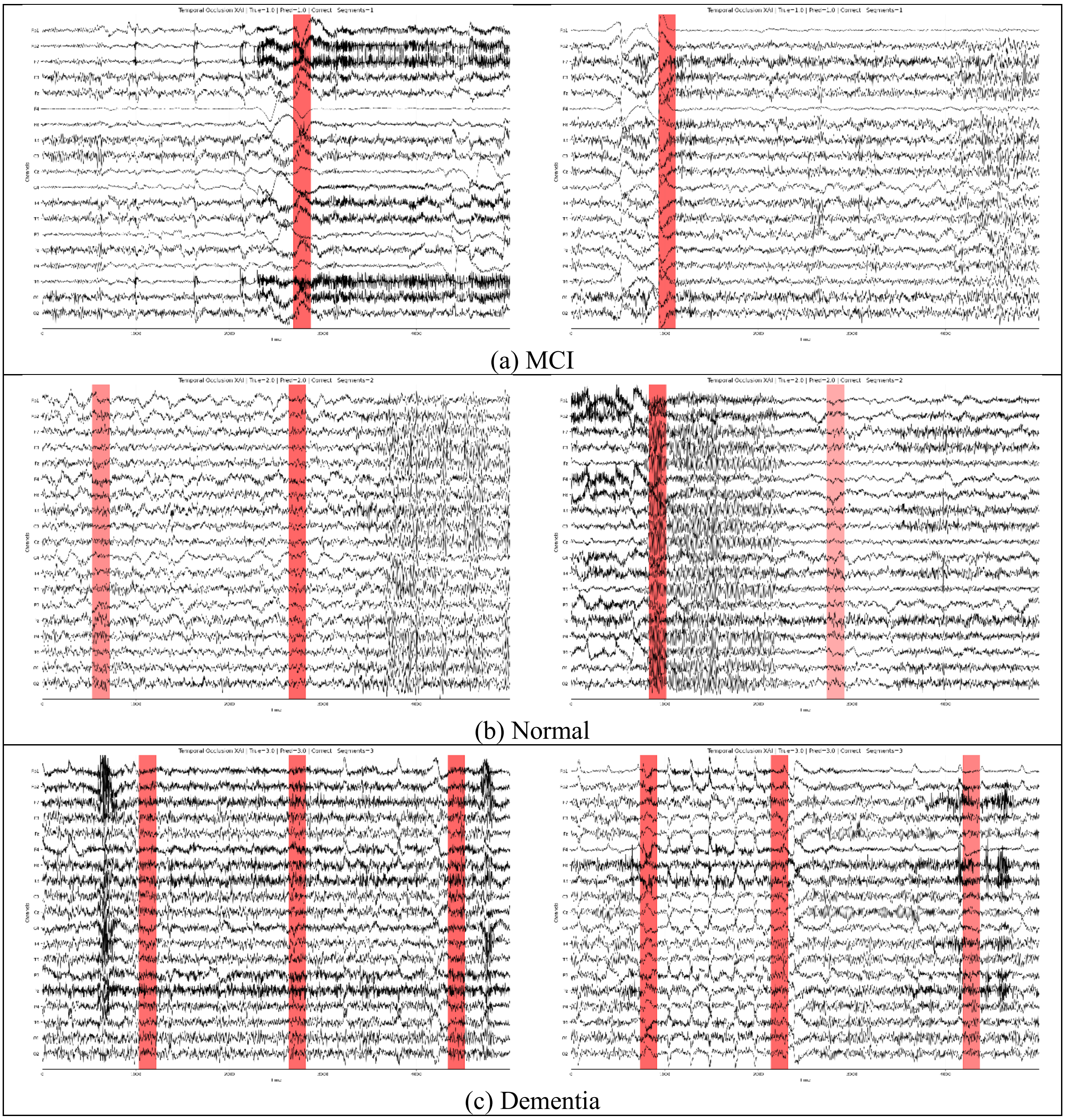

**Figure 9:** Temporal occlusion sensitivity maps for representative EEG samples from the (a) MCI, (b) Normal, and (c) Dementia classes.

Figure 9 presents the results of the temporal occlusion analysis. The highlighted windows indicate the time intervals for which masking produced the largest change in the model output. Since each window was masked across all channels at the same time, the maps should not be interpreted as electrode-specific or spatial explanations. They show only that the prediction is sensitive to information within particular temporal regions of the input.

The broad responses observed across channels may be related to distributed temporal activity, but they may also be influenced by changes in waveform amplitude or signal power. The present analysis cannot separate these possibilities. Therefore, the highlighted regions are not considered direct electrophysiological markers of MCI or Dementia. They provide a limited description of model sensitivity and should be interpreted together with the ablation results, which showed that temporal processing had the largest contribution to classification performance.

The occlusion windows were not selected randomly. A fixed-length window was moved systematically along the temporal axis, and the change in the predicted class score was calculated at each position. Nevertheless, this procedure provides only input-level temporal sensitivity and does not explain the internal contribution of the fused 194-dimensional feature vector or the three feature-extraction branches separately. Gradient-based attribution on the fused features and branch-specific perturbation analysis will be considered in future work.

## 3.5. Statistical analysis

We conducted a paired statistical analysis using results from the Teacher and Student models across 10 matched runs [30]. Both models used the same data partition and random seed in each run. The analysis examined whether the differences in accuracy, sensitivity, specificity, precision, and F1-score were consistent across runs. Recall was not analyzed separately as it was identical to sensitivity under the adopted calculation.

**Table 5:** Results of the paired statistical analysis of Teacher and Student model performance across 10 matched runs.

| Metric | Mean Difference | Paired t-test p | 95% CI of Difference |
| --- | --- | --- | --- |
| **Accuracy** | 0.0006 | 0.2526 | [-0.0006, 0.0018] |
| **Sensitivity** | 0.0007 | 0.2504 | [-0.0006, 0.0019] |
| **Specificity** | 0.0003 | 0.2883 | [-0.0003, 0.0009] |
| **Precision** | 0.0006 | 0.2340 | [-0.0005, 0.0018] |
| **F1-score** | 0.0007 | 0.2330 | [-0.0005, 0.0018] |

Table 5 presents the paired statistical comparison of the Teacher and Student models across 10 matched runs. The mean differences were small for all metrics. None of the differences were statistically significant, as all p-values were above 0.05 and all confidence intervals included zero. Therefore, the results provide no evidence of a consistent performance difference between the two models.

# 4. Discussions

In this study, we proposed an end-to-end adaptive EEG classification framework for detecting MCI, Normal, and Dementia cases from resting-state EEG recordings in the CAUEEG dataset. The model was designed to learn complementary information directly from multichannel EEG segments by combining three feature extraction branches within a single architecture. A graph-based branch was used to capture spatial relationships among EEG electrodes via Chebyshev graph convolution; a temporal convolution branch was included to model short-range signal dynamics; and a learnable graph wavelet branch was introduced to represent multiscale spectral characteristics. These learned features were then fused and passed to a teacher–student classification scheme, where the Teacher branch guided the Student branch through joint supervision, knowledge distillation, and feature matching through joint supervision, knowledge distillation, and feature matching. In the multiclass setting, both teacher and student models produced highly consistent results across repeated runs, with mean accuracies of $0.9494 \pm 0.0035$ and $0.9488 \pm 0.0031$, respectively. In the binary setting, where MCI and Dementia were grouped into an abnormal class, performance further improved, with the student model achieving 0.9694 accuracy, 0.9533 specificity, 0.9752 precision, and 0.9766 F1-score.

**Table 6:** Results reported in representative CAUEEG studies using different classification tasks and evaluation protocols.

| Authors | Year | Method | Setting | Split / Evaluation Protocol | Accuracy (%) | Comparison Status |
| --- | --- | --- | --- | --- | --- | --- |
| Kim et al. [1] | 2023 | CEEDNet | CAUEEG-Dementia; Normal vs MCI vs Dementia | Predefined train/validation/test split | 74.66 | Same task, different split |
| Kim et al. [1] | 2023 | CEEDNet | CAUEEG-Abnormal; Normal vs Abnormal | Predefined train/validation/test split | 79.16 | Same task, different split |
| Grillenberger et al. [4] | 2026 | 1D-Attention | CAUEEG; MCI classification | 5-fold cross-validation | 70.11 | Different task and protocol |
| Li et al. [5] | 2026 | PowerSyncNet | CAUEEG; multiclass cognitive-state classification | 5-fold cross-subject validation | 85.55 | Similar task, different protocol |
| Tveter et al. [6] | 2026 | Depth Ensemble | CAUEEG; Normal vs MCI vs Dementia under dataset shift | 80/20 holdout under dataset shift | 68.21 | Same classes, different evaluation setting |
| Tveter et al. [6] | 2026 | Deep Ensemble | CAUEEG; Normal vs MCI vs Dementia under dataset shift | 80/20 holdout under dataset shift | 67.18 | Same classes, different evaluation setting |
| Proposed model | 2026 | Adaptive feature learning with KD | CAUEEG; Normal vs MCI vs Dementia | Segment-level 80/20 holdout; average over 10 runs | 94.94 | Not directly comparable |
| Proposed model | 2026 | Adaptive feature learning with KD | CAUEEG; Normal vs Abnormal | Segment-level 80/20 holdout | 96.94 | Not directly comparable |
| Proposed model | 2026 | Adaptive feature learning with KD | CAUEEG; Normal vs MCI vs Dementia | Subject-based 80/20 holdout | 84.57 | Subject-independent evaluation |

Table 6 summarizes results reported in representative studies using the CAUEEG dataset. The comparison status is provided to show differences in task definition and evaluation protocol. None of the listed studies is directly comparable with the proposed model under exactly the same experimental conditions. Some studies use the same diagnostic classes but apply different data partitions, while others consider different classification tasks or dataset-shift settings. The proposed subject-based holdout evaluation produced an accuracy of 84.57%, which is lower than the segment-level result of 94.94%. This difference demonstrates the effect of the partitioning strategy on model performance. Therefore, the values in Table 6 are presented for context and should not be interpreted as a direct performance ranking.

The computational requirements of the Teacher and Student inference paths were also examined to assess their suitability for practical use. The results are presented in Table 7.

Table 7. Computational characteristics of the Teacher and Student inference paths.

| Model | Trainable parameters | FP32 model size (MB) | Inference time (ms/segment) | Peak activation memory (MB) | Supported MFLOPs |
| --- | --- | --- | --- | --- | --- |
| Teacher inference path | 100637 | 0.3839 | 2.4575 | 2.4707 | 7.4743 |
| Student inference path | 104733 | 0.3995 | 2.9427 | 2.4707 | 7.4823 |

**Note:** Inference time was measured on an NVIDIA GeForce RTX 3090 with a batch size of 1, using five warm-up runs and 20 timed runs. The FLOP values include operations supported by the PyTorch profiler. Some graph operations, including eigendecomposition, may not be included.

Table 7 shows that the Teacher and Student inference paths have similar computational requirements because both use the same multi-branch feature extractor. The Student pathway contains 104,733 trainable parameters, compared with 100,637 parameters for the Teacher pathway. It also requires slightly more inference time, with 2.9427 ms per segment compared with 2.4575 ms for the Teacher. Both pathways use approximately 2.4707 MB of peak activation memory. Therefore, the current Student architecture does not provide model compression or faster inference.

The main advantages of the proposed method in this study are as follows:

1) One of the strongest aspects of the proposed framework is that it brings together spatial, temporal, and multiscale EEG information within a single model. By combining graph-based feature extraction, temporal convolution, and graph wavelet analysis, the method learns complementary signal characteristics rather than relying on a single representation.

2) The teacher and student classifiers utilize different classifier architectures; but presently, the student classifier is not small in terms of computation. This can be seen in Table 7 below where it is shown that the student network contains slightly more parameters and takes slightly longer inference time to complete than the teacher classifier network.

3) Another strength of the paper is that it goes beyond just being an accuracy study by including ablation studies, statistical comparison of pairs, and explainability using temporal occlusions. This makes it easier to understand the framework and identify which factors are important for the performance of the framework.

The limitations of the proposed method are as follows:

1) Although the reported performance is high, the experiments were carried out on a single dataset. This means that the framework's generalizability to other EEG datasets, recording systems, or clinical environments still needs to be verified through external validation.

2) The study used a holdout strategy with an 80%/20% split, and while repeated runs with different seeds were reported for multiclass classification, the evaluation is still not as strong as a large-scale multi-center validation. Performance under broader subject variability, therefore, remains an open question.

3) The ablation results suggest that the knowledge distillation component did not improve performance under the current parameter setting, since the model without KD and the student-only version produced very similar or slightly better results. This means that the benefit of the distillation strategy may depend on further tuning and may not yet be fully optimized in the present setup.

4) Even though the explainability results are useful, the temporal occlusion analysis still provides an indirect interpretation of the model’s behavior. It highlights influential input regions, but it does not fully explain the internal decision process of the learned feature space.

5) The temporal occlusion method masks all channels within the same time window and therefore cannot identify the contribution of individual electrodes. It also cannot determine whether the observed model response is caused by clinically relevant temporal patterns or by basic signal properties such as amplitude and power. Channel-wise occlusion and frequency-specific attribution analyses are needed before making spatial or electrophysiological interpretations.

# 5. Conclusions

In conclusion, this study presented an end-to-end adaptive EEG classification framework for distinguishing MCI, Normal, and Dementia cases from resting-state EEG signals. By combining graph-based spatial modeling, temporal convolution, and multiscale graph wavelet analysis within a teacher–student learning framework, the proposed method learned complementary EEG representations and achieved strong classification performance. The results showed that both the Teacher and Student models performed very closely in the multiclass task, while the binary classification setting produced even higher accuracy. The ablation study further demonstrated that temporal information played the most critical role in the proposed architecture, while the graph-based branches provided additional support. The explainability analysis also showed that the model focused on meaningful temporal regions rather than arbitrary signal segments. These findings suggest that the proposed framework provides an accurate, stable, and interpretable solution for EEG-based classification of cognitive impairment. At the same time, further validation on larger and more diverse datasets will be important for confirming its robustness and broader clinical applicability.

There are numerous directions for future research regarding the proposed framework. First, one of the main goals is to test the proposed framework on large and diverse EEG data sets in order to study the robustness of the framework under different recording conditions and different subjects' demographics. Moreover, validation of the framework on external data sets would provide additional insights into the generalization capabilities of the model. The next possible direction would be the further improvement of the proposed teacher-student architecture as the current analysis demonstrates that the effect of knowledge distillation can be even higher with the help of more effective loss balancing or different distillation approaches.

# Data availability

The publicly available CAUEEG dataset analyzed in this study is available from the source described in [1].

# Funding

The first author wishes to acknowledge project funding from the University of Southern Queensland through an International PhD Stipend Research Scholarship and a University of Southern Queensland International Fee Research Scholarship (2023-2026).

# Declaration of competing interest

The authors declare that they have no known competing financial interests or personal relationships that could have appeared to influence the work reported in this paper.